\pdfoutput=1
\documentclass[journal]{IEEEtran}

\usepackage[T1]{fontenc}
\usepackage[utf8]{inputenc}
\usepackage{lmodern}
\usepackage{cite}
\usepackage{graphicx}
\usepackage[caption=false,font=footnotesize]{subfig}
\usepackage{xcolor}
\usepackage{booktabs}
\usepackage{url}
\usepackage{microtype}
\usepackage[hidelinks]{hyperref}

\usepackage{makecell}

\usepackage[normalem]{ulem}

\usepackage{xcolor}
\usepackage[normalem]{ulem}

\usepackage{amssymb}

\usepackage[most]{tcolorbox}

\newtcolorbox[auto counter]{scenariobox}[1]{
    colback=black!3,
    colframe=black!75,
    colbacktitle=black!75,
    coltitle=white,
    fonttitle=\bfseries\small,
    fontupper=\small,
    title={Box~\thetcbcounter. #1},
    sharp corners,
    boxrule=0.5pt,
    left=5pt,
    right=5pt,
    top=5pt,
    bottom=5pt,
    before skip=8pt,
    after skip=8pt
}

\usepackage{tikz}
\usepackage{eso-pic}
\usetikzlibrary{arrows.meta}

\definecolor{ioaGray}{RGB}{100,116,139}
\definecolor{ioaTeal}{RGB}{15,118,110}

\newif\ifshowoutline
\showoutlinefalse

\title{Internet of Artifacts: An Artifact-Centric Paradigm for Networked Autonomous AI Systems}

\author{Raoul Raftopoulos, Giacomo Morabito}

\begin{document}
\maketitle
\AddToShipoutPictureFG*{\AtTextUpperLeft{\put(0,\LenToUnit{9pt}){%
  \setlength{\fboxsep}{3pt}\setlength{\fboxrule}{0.6pt}%
  \fbox{\parbox[b]{\dimexpr\textwidth-2\fboxsep-2\fboxrule\relax}{\footnotesize\rmfamily\mdseries\upshape
  This work has been submitted to the IEEE for possible publication. Copyright may be transferred without notice, after which this version may no longer be accessible.}}}}}
\thispagestyle{empty}
\begin{abstract} 

Current infrastructures for autonomous AI systems organize collaboration around agents. Accordingly, significant research efforts are being devoted to enabling agent interconnection, coordination, and cooperation within emerging frameworks referred to as the \emph{Internet of AI Agents}.

Users, however, are ultimately interested in the \emph{artifacts} they seek to obtain rather than in the instruments, i.e., the agents, that build them. 
Therefore, there is a potential mismatch between the agent-centric design of current infrastructures and the artifact-centric nature of user objectives.
This mismatch may limit the realization of objectives across independent administrative domains, hinder the discovery and reuse of existing results, and introduce unnecessary dependencies between objectives and their executors.

This paper introduces the \emph{Internet of Artifacts} (IoA), an alternative architectural paradigm for interconnected AI systems that treats artifacts, rather than agents, as the fundamental abstraction.
IoA enables artifacts to be discovered, exchanged, composed, and competitively realized by organizations using their own capabilities, with rewards granted upon verification. 
We have implemented a prototype of the main IoA components which we tested for the realization of a software-defined radio (SDR) testbed.
The experimental results illustrate some of the potentials of the IoA. 
\end{abstract}


\section{Introduction}
\label{sec:introduction}

The Internet was originally designed to enable communication
between hosts and access to remote computing resources.
As its use evolved toward information distribution and retrieval,
Content-Centric Networking (CCN) proposed a change in the
fundamental networking abstraction: from communicating with
hosts to retrieving named
content~\cite{jacobson2009networking}.

A similar shift in perspective can be envisioned for
infrastructures supporting autonomous AI systems.
The Internet of Agents~\cite{chen2025internet} and emerging
interoperability protocols~\cite{mcp2026,a2a2026} enable
agents to discover one another, access external capabilities,
and collaborate across platforms.
From the user's perspective, however, the purpose of these
interactions is to obtain artifacts, such as software,
datasets, models, experimental results, or communication
systems. Their realization remains dependent on the
capabilities accessible to the agents involved.

The realization of a complex system may require software
components, specialized knowledge, physical equipment,
and {} computational resources.
Some components may already exist within other organizations,
while others could be produced more efficiently by
organizations with access to more capable AI models,
specialized equipment, or proprietary knowledge.
In agent-centric infrastructures, exploiting such
opportunities generally requires discovering suitable
agents and orchestrating their capabilities.
However, the requester may have limited knowledge of
the capabilities available across the ecosystem
{}
and of how {}
they could be combined to achieve the intended
objective.

{}

{}
This may result in higher costs, longer completion times,
or failure to achieve the intended objective.
Meanwhile, organizations may possess capabilities that could
be applied to additional tasks at relatively low marginal
costs. Differences in the cost of producing equivalent
results create an economic opportunity: a requester could
obtain an artifact for less than its internal realization
cost,
{}
while its provider receives a reward exceeding
its realization cost.

These considerations motivate a shift from agent-centric
to artifact-centric infrastructures, in which artifacts
constitute the fundamental abstraction for distributed
objective realization. An artifact may represent an
existing resource, a contribution to an objective, or an
entity yet to be realized. Organizing interactions around
artifacts decouples objectives from their executors and
allows contributions to retain their value beyond
individual execution sessions.

We introduce the Internet of Artifacts (IoA), an architecture
that enables artifacts distributed across independent
organizations to be discovered, exchanged, composed, and
realized over the Internet.
Requesters specify the artifacts they need, while organizations
autonomously compete to realize missing artifacts using their
own capabilities.
{}
Organizations are free to combine AI agents,
conventional software, and human expertise.
The first result satisfying the acceptance criteria
receives the offered reward.
{}
Accepted artifacts can be reused for other objectives.

We implement a proof of concept of the IoA focusing on a software-defined radio
(SDR) testbed to investigate the realization of
communication links through contributions from
organizations with heterogeneous capabilities.
Our experimental investigation addresses three
fundamental questions.
Can organizations achieve their objectives faster
and at a lower computational cost by exploiting
the capabilities available across the IoA?
Can small organizations relying on locally hosted
AI models successfully compete with organizations
having access to large commercial models?
And how effectively can existing Internet protocols
support the communication requirements of the IoA?

{}

The remainder of the paper introduces the related work
(Section~\ref{sec:related-work}), the artifact abstraction
and realization mechanisms (Section~\ref{sec:Artifact}),
and the networking architecture (Section~\ref{sec:networking}).
Sections~\ref{sec:proof-of-concept}
and~\ref{sec:experimental-evaluation} describe the prototype
and its evaluation, respectively.
Finally, Section~\ref{sec:08} concludes the paper.
{}

\section{Related Work}
\label{sec:related-work}

The concept of artifact has been exploited in the literature in several contexts.
For example, in artifact-centric business process modeling, business activities are organized around artifacts and their evolution~\cite{nigam2003business}.
Other relevant efforts, such as the W3C PROV data
model and RO-Crate, focus on the description of
digital resources to facilitate their discovery
and reuse and to maintain information regarding
their provenance~\cite{moreau2013prov,
soilandreyes2022rocrate}.
In the IoA, artifacts can be used to describe resources that are already available as well as entities that have yet to be realized.

The exploitation of functionalities made available by different entities for the realization of complex objectives has been largely investigated in the context of service-oriented computing.
For example, in~\cite{zeng2004qos} the problem of selecting and composing services taking into account the requirements in terms of functionalities
and quality of service is addressed.
Observe that in such a case the focus is
on the functionalities made available by service providers,
whereas in the IoA the focus is on the artifacts needed to
achieve a given objective.
{}
The requester can thus specify the required
artifacts without knowing the services, resources,
and capabilities needed for their realization.

For what concerns the collaboration among
autonomous agents, a relevant example is the
Internet of Agents~\cite{chen2025internet}.
Furthermore, protocols such as MCP~\cite{mcp2026}
and A2A~\cite{a2a2026} have been introduced to enable agents to exploit external tools and interact with other agents, respectively.
Interestingly, the concept of artifact is used in A2A as well.
More specifically, in A2A artifacts represent the results of the execution of tasks by agents.
Observe, however, that A2A provides mechanisms for the discovery of agents based on the functionalities they advertise, whereas it does not provide mechanisms for requesting the
realization of an artifact independently of the agents that will be involved in its realization.
Furthermore, artifacts in A2A are identified
within the scope of the tasks that generate them.
Conversely, in the IoA, artifacts can be discovered and composed independently of the entities and tasks involved in their realization.
Therefore, in the IoA, the requester can focus on the desired features of the artifact and the economic value she attributes to its realization,
rather than on who will realize it and how.

The use of economic mechanisms for the allocation of tasks to entities that have the capabilities required for their execution has been investigated in several contexts.
An early example is the Contract Net
Protocol~\cite{smith1980contract}.
In most auction-based schemes the entity that will execute a task is selected based on the bids received before the execution of the task.
Conversely, in schemes based on bounty
hunting~\cite{wicke2015bounty}, several entities
can compete for a reward by executing the same task.
Such an approach is exploited in the IoA for the realization of missing artifacts.
In this way the requester does not need to select the entities that will contribute to the realization of the artifacts in advance.

The problem of decomposing a complex objective into simpler objectives whose realization can be assigned to different entities has been addressed in the context of crowdsourcing.
A relevant example of efforts in this context
is CrowdForge~\cite{kittur2011crowdforge}.
Particularly interesting from our perspective is the approach proposed in Agent Hunt \cite{brown2026agent}, where
agents compete for rewards by introducing and proving lemmas that can be exploited by other agents in subsequent proofs.
In such a context, all the contributions made by the agents can be verified using the same formal proof environment.

In the IoA, instead, artifacts can be of very different nature and, accordingly, different procedures might be required to verify their correct realization.
Furthermore, their realization might involve
the exploitation of knowledge, computing
capabilities, and physical resources which are privately maintained by different organizations.

Several of the mechanisms exploited in the IoA have, thus, been investigated in the literature, although in different contexts and with different objectives.
What is novel in the IoA is that all such
mechanisms are exploited in the context of a networking architecture in which interactions among autonomous entities are driven by the artifacts they need or can contribute to realize.
{}

\begin{figure*}[!t]
    \centering
    \includegraphics[width=\textwidth]
    {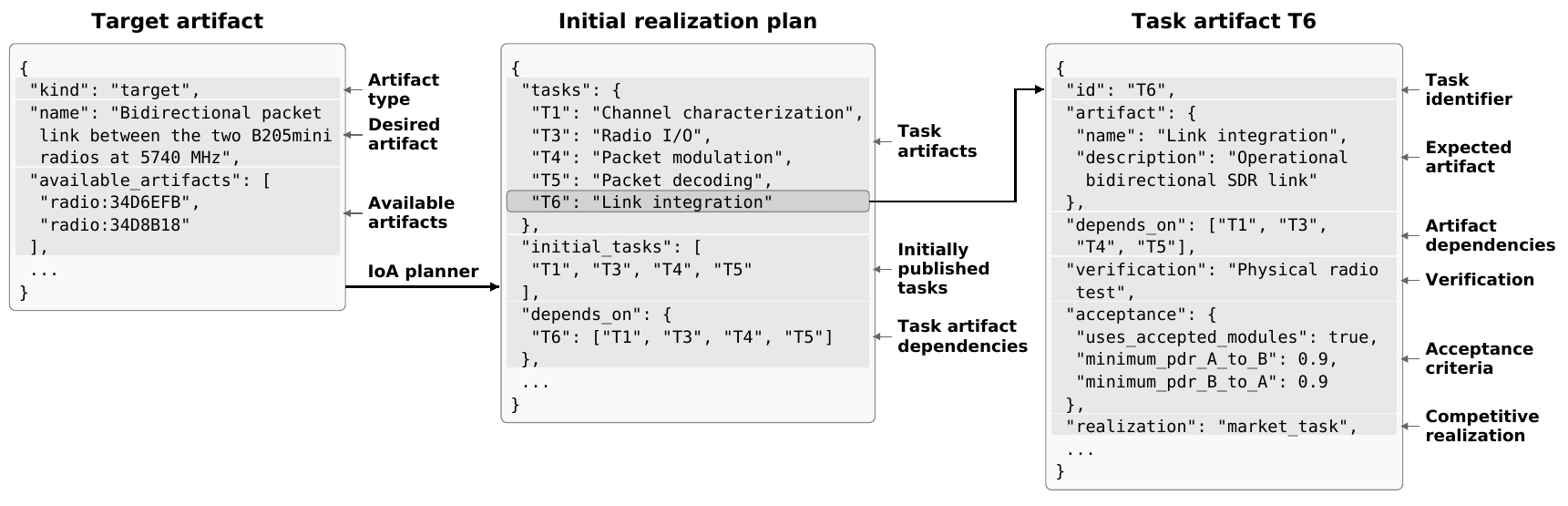}
    \caption{Target artifact, initial realization plan,
    and task artifact for SDR link integration.}
    \label{fig:ioa-sdr-case}
\end{figure*}

\section{The Artifact}
\label{sec:Artifact}

In the IoA an organization expresses an objective by
specifying the artifact it wishes to obtain.
Some of the artifacts required for its realization
may already exist within other organizations,
while others may need to be produced.
The IoA enables organizations to discover, exchange,
compose, and realize artifacts over the Internet.

To make the following discussion more concrete,
we consider a laboratory seeking to realize an experiment involving two
bidirectional links between the same two
software-defined radios (SDRs). {}

\subsection{The Artifact Abstraction}
\label{sec:ioa-artifacts}

Realizing an objective may involve entities of
different nature. The development of a software
system, for instance, may require existing software
components, datasets, AI models, specialized
knowledge, and physical devices for its validation.
IoA represents these entities through a common
abstraction, the \emph{Artifact}.

An Artifact is a uniquely identifiable,
machine-readable representation of an existing
entity or an entity to be realized.
Beyond the resources listed above, it may also
represent autonomous agents, plans, tasks, results,
and verification evidence.
When the represented entity is physical, the
description specifies its capabilities and interfaces.

An artifact $a$ is described by the tuple
\begin{equation}
    a=(\iota_a,\tau_a,o_a,\kappa_a,x_a,\pi_a),
    \label{eq:artifact}
\end{equation}
where $\iota_a$ is its identifier, $\tau_a$ its
type, $o_a$ its managing organization, $\kappa_a$
its semantic and capability description, $x_a$
its content or references, and $\pi_a$ its access
policy.

{}

{}

An artifact may itself represent a collection
of interrelated artifacts.
Since individual constituents may themselves
be composite artifacts, complex entities can
be represented recursively.

{}

Accordingly, artifacts are interconnected through typed
relationships, forming a directed graph
\begin{equation}
    \mathcal{G}=(\mathcal{A},\mathcal{E}), \qquad
    \mathcal{E}\subseteq
    \mathcal{A}\times\mathcal{L}\times\mathcal{A},
    \label{eq:artifact-graph}
\end{equation}
where $\mathcal{A}$ is the set of artifacts and
$\mathcal{L}$ is the set of relationship types,
including \emph{depends-on}, \emph{composed-of},
\emph{uses}, \emph{produced-by}, and
\emph{derived-from}.
The graph captures the relationships between
artifacts regardless of where their records
and content are maintained.

{}

In our scenario, the SDR testbed can be represented
through two endpoint artifacts, each comprising its
physical radio, software, and configuration artifacts.
An artifact representing a realized link can then
\emph{use} both SDR artifacts and \emph{depend-on}
their configuration artifacts.

Each organization manages its own artifacts and
determines how they can be discovered, accessed,
and used. An organization may expose artifact
descriptions while restricting access to their
content or supported operations, or keep artifacts
entirely private.

Private artifacts can nevertheless contribute
to objectives pursued by other organizations.

In our example, one organization possesses a
private spectrum map from which a channel-selection
artifact for the second link can be derived.
The organization can provide the selected channel
without disclosing the underlying map. By exchanging
the resulting artifact, the requester benefits from
capabilities that would otherwise remain inaccessible,
while their owner retains control over them.

Artifacts produced for a given objective can
be discovered and reused for the realization of
other objectives, subject to their access policies
and compatibility with the new requirements.

\begin{figure*}[!t]
    \centering
    \includegraphics[width=\textwidth]
        {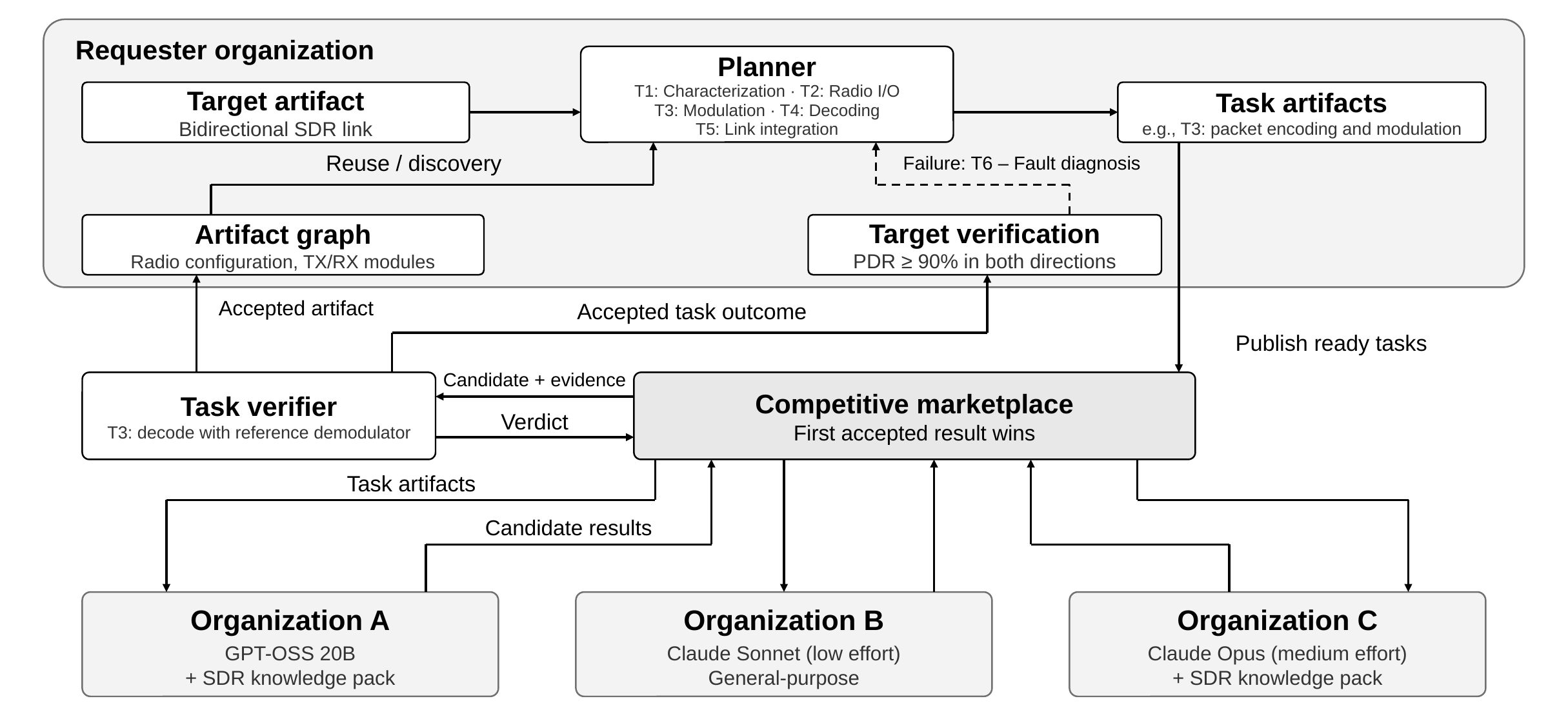}
    \caption{Artifact realization workflow.}
    \label{fig:ioa-workflow}
\end{figure*}

\subsection{Artifact Realization}
\label{sec:ioa-realization}

{}

A requester organization expresses an objective through
a target artifact $a^\star$, whose specification describes
the desired outcome and the conditions under which it is
considered achieved. A target may represent a new entity,
a composition of existing artifacts, or an evolution of
an existing artifact.

In our example, the laboratory specifies a target artifact
for each SDR link, with minimum packet delivery ratio
and payload throughput in both directions.

A planner identifies the artifacts required to realize
the target and explores the available artifact descriptions.
Requirements that can be satisfied by existing artifacts
are incorporated into the realization plan, while missing
contributions give rise to task artifacts.

A task artifact specifies the expected result,
its dependencies, the acceptance criteria,
the offered reward, and the completion deadline.

{}

Fig.~\ref{fig:ioa-sdr-case} illustrates the target
artifact for one of the SDR links and the corresponding
initial realization plan. The target artifact includes
references to the two available SDR artifacts, while
the realization plan identifies the missing contributions
and their dependencies. The figure also shows an excerpt
of the task artifact specifying link integration (T6),
including the artifacts required for its realization
and the criteria for its acceptance.

{}

Fig.~\ref{fig:ioa-workflow} illustrates the workflow
executed for the realization of the target artifact.

Tasks whose dependencies have been satisfied can be
pursued concurrently.

Different organizations may realize the same artifact
using different resources and strategies.

In our scenario, one organization may diagnose a receiver
fault using an AI model, whereas another may exploit a
private calibration table. These alternatives may involve
substantially different realization costs.

The IoA exploits this diversity through a competitive
marketplace. The requesting organization publishes task
artifacts whose dependencies have been satisfied, allowing
potential providers to discover their requirements and
offered rewards. Organizations independently decide whether
to participate according to their capabilities, expected
realization costs, and potential rewards.

Multiple organizations can pursue the same task concurrently
and submit candidate artifacts for verification. The
requester can therefore obtain contributions from
organizations whose capabilities and implementation
strategies need not be known in advance.

Each candidate artifact is evaluated against the acceptance
criteria specified by the task. Depending on the nature
of the artifact, verification may involve software tests,
inspection of evidence, measurements, or execution on
physical resources.

In the SDR case, device readback can verify a configuration,
while trial transmissions can test a proposed correction.
A separate process can decode captured IQ samples and check
the packet delivery ratio and throughput of the link.

The first candidate that passes verification satisfies
the task, and its provider receives the offered reward.
The competition is then closed. If no candidate satisfies
the acceptance criteria before the deadline, the task
closes without a reward. Organizations bear the costs
of their own attempts.

An organization contributing to a task may itself require
artifacts that it cannot produce using its own capabilities.
It can express these requirements as additional target
artifacts and initiate further realization processes.
An organization may therefore act simultaneously as a
provider for one task and as a requester for others,
allowing complex artifacts to be realized through
multiple levels of composition.

Once the required contributions have been obtained and
composed, the resulting artifact is evaluated against
the acceptance criteria of the target. A failed
verification may reveal additional requirements,
triggering the creation of new task artifacts and
allowing the realization plan to evolve during execution.

{}

\section{Interconnecting artifacts: the Internet of Artifacts}
\label{sec:networking}

\begin{figure}[t]
    \centering
    \includegraphics[width=0.56\columnwidth]{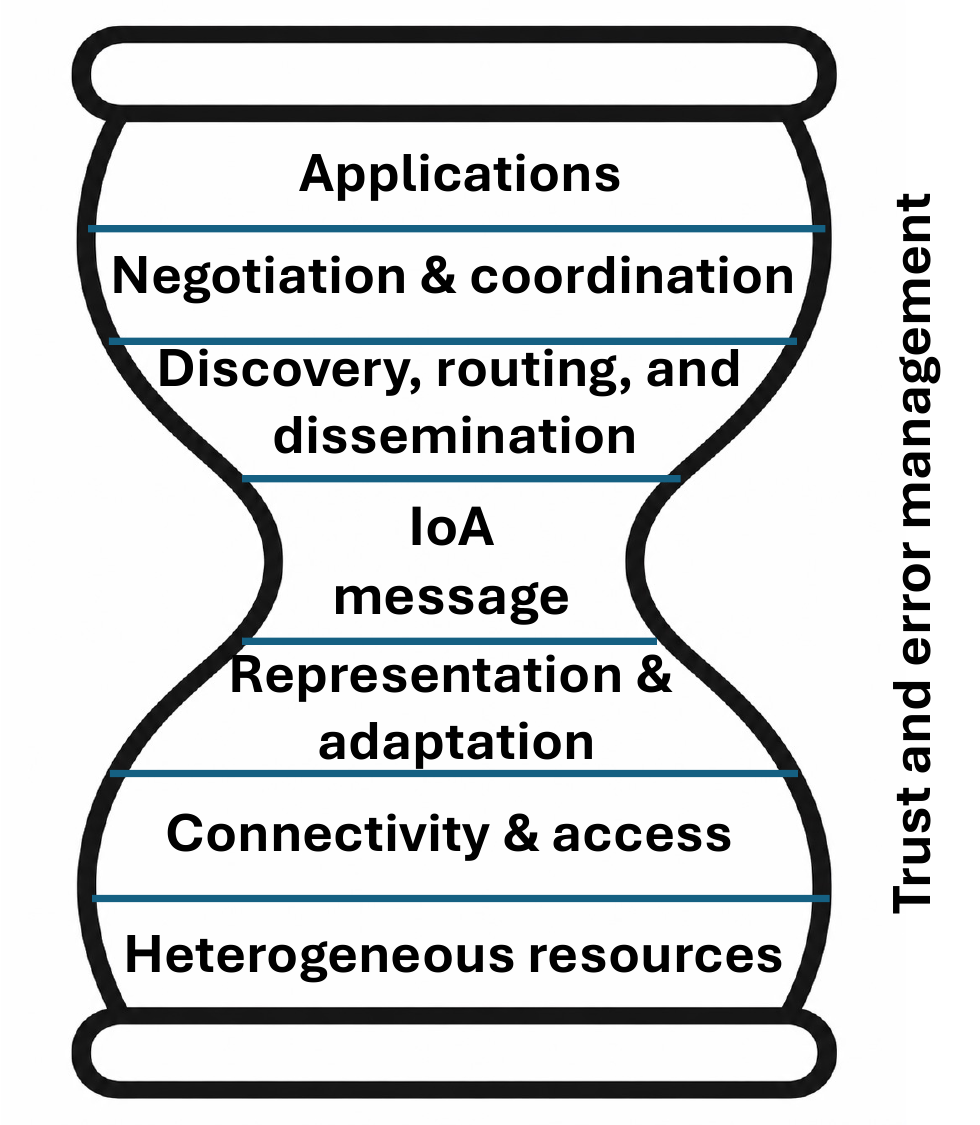}
    \caption{IoA protocol stack.}
    \label{fig:ioa_stack}
\end{figure}

Fig.~\ref{fig:ioa_stack} illustrates the
protocol stack of the IoA.
{}
The objective is to enable interactions among
organizations independently of the technologies used
to access their resources and the strategies adopted
for artifact realization.
To this purpose,
we introduce a common set of messages, referred to as \emph{IoA
messages}, at the waist of the protocol stack.
Different types of IoA messages can be used for the
publication, discovery, retrieval, and realization of artifacts and for
the exchange of information regarding their state. The format and
semantics of such messages should be independent of the protocol used
to transfer them.
{}
In the following, we discuss the functionalities
and networking challenges associated with the different
layers of the protocol stack.

{\bf Connectivity and access.}
{}
Communications among organizations can exploit
existing Internet protocols, including HTTP over TCP
or QUIC and message-oriented communication protocols.

Access to the resources represented by artifacts, instead, might involve
protocols that depend on the nature of the resources.
{}
For example, software artifacts may be retrieved
over HTTP, while physical devices may be accessed
through device-specific interfaces.
Similarly, A2A and MCP can be exploited to interact with
agents and access tools, respectively. Observe that the IoA need not
impose the use of any of the above protocols for interactions internal
to an organization.

{\bf Representation and adaptation.}
An organization should be able to expose artifacts independently of
the data models and technologies used to manage its resources. To this
purpose, adapters can be introduced that map resource descriptions
and interfaces onto the artifact abstraction introduced in Eq.~(1).
Such descriptions could be encoded using JSON-LD, so that the semantics
of their attributes can be associated with shared vocabularies. For
example, an adapter for an SDR could expose its supported frequency
bands and sampling rates and translate authorized requests into
operations of the corresponding hardware driver.
{}

{}
An IoA message could include identifiers of the
message, the artifacts involved, the originating
organization, and the corresponding interaction.
The payload depends on
the message type and may include an artifact description, a set of
requirements, a candidate result, or verification evidence. Large
amounts of data, e.g., IQ samples, need not be included in IoA messages:
references to their content and associated digests can be exchanged
instead.

{}

{\bf Discovery and routing and dissemination.}
An organization might know the identifier of an artifact or just the
features of the artifact it needs. In the former case, identifiers
including a domain name and a locally unique component could allow DNS
to be exploited to locate an appropriate resolution service. In the
latter case, the destination of a discovery message cannot be determined
in advance. To address this issue, the approaches developed in the
context of content-based routing~\cite{carzaniga2004routing} could be
exploited. More specifically, IoA routers operating at the application
layer could maintain forwarding tables associating neighboring IoA
routers with predicates describing the artifacts available through them
or the classes of tasks of interest to the organizations they serve.
For the distribution of such information across domains, mechanisms like
the path-vector mechanism exploited in BGP~\cite{rfc4271} could be
adapted. In this context, relevant issues include the aggregation of
predicates, the withdrawal of obsolete advertisements, and the avoidance
of forwarding loops.

{}
In the IoA, discovery messages should reach multiple
organizations potentially interested in competing
for the realization of an artifact.

Intermediate routers could also cache artifact descriptions and, when
allowed, immutable artifact content. The reuse of an artifact, however,
requires checking the compatibility of its features and verification
conditions with the requirements of the requester.

{\bf Negotiation and coordination.}
{}
Competitive artifact realization does not require
prior negotiation of task assignments.
Negotiation might be required, instead,
when access to an existing artifact is subject to conditions regarding
its use or when several organizations wish to share the costs of the
realization of artifacts with compatible requirements. In the latter
case, the organizations should agree on the acceptance criteria, reward,
deadline, and access rights to the resulting artifact.

{}
Coordination requires messages concerning candidate
submission and verification to refer to the same task
and artifact revisions.
This allows different organizations
to cooperate in the realization of a target artifact while maintaining
their autonomy in deciding how to pursue individual tasks.

Since the
realization of a task may generate other task artifacts, mechanisms
for limiting the propagation of requests and the resources committed
to their realization are also needed.
{}
Deadlines and budget constraints on derived tasks
could be exploited to this purpose.

{\bf Trust and error management.}
These functionalities are relevant at different layers of the protocol
stack.
For example, secure communication channels alone cannot
guarantee the authenticity of an artifact obtained from an
intermediate repository.
To this end, signed artifact descriptions and
verification records could be exploited.
Furthermore, the retransmission of messages or the
concurrent submission of candidate artifacts should not result in the
assignment of multiple rewards for the same task. The managing
marketplace should, therefore, maintain an authoritative task state and
execute acceptance and reward assignment as an atomic operation.
Similarly, evidence associated with an artifact should refer to the
specific revision that has been verified, so that the validity of the
evidence can be reassessed when the artifact evolves.
{}
\section{Proof of Concept}
\label{sec:proof-of-concept}

We implemented a prototype of the main IoA components
to investigate the realization of a bidirectional SDR
link through contributions from organizations with
different capabilities.

The laboratory makes available two Ettus USRP B210
radios placed inside an RF-shielded enclosure,
operating at 5740~MHz with a sampling rate of
1~MS/s and accessible through a restricted
implementation of the USRP Hardware Driver (UHD)
Python API.

Artifact descriptors are encoded in JSON and stored
in a SQLite database together with their relationships,
task states, verification outcomes, and reward
settlements.

Organizations exchange IoA messages over HTTP,
MQTT~5.0, or NATS.
The three protocol adapters support the same message
format and semantics, allowing organizations using
different protocols to participate in the same
competition.

\subsection{Target Specification and Realization Planning}
\label{subsec:realization-planning}

The target artifact reported in
Fig.~\ref{fig:ioa-sdr-case} specifies a bidirectional
communication link employing differential binary
phase-shift keying (DBPSK) and achieving a packet
delivery ratio (PDR) of at least 90\% in both directions.

Its realization requires artifacts concerning channel
characterization, radio I/O, packet modulation,
packet decoding, and link integration.
Their dependencies, interfaces, and acceptance
criteria are specified by the planner.
The initial realization plan is illustrated in
Fig.~\ref{fig:ioa-sdr-case}.

\subsection{Provider Organizations}
\label{subsec:provider-organizations}

Table~\ref{tab:ioa-providers} reports the configurations
of the six participating organizations, which differ
in their computational resources, AI models, and
specialized knowledge of SDR communication systems.

All organizations can exploit the knowledge of their
underlying AI models and retrieve publicly available
documentation. Specialized (SP) organizations,
as opposed to general-purpose (GP) organizations,
also maintain private knowledge artifacts concerning
SDRs.

Each organization has its own execution environment
and assesses its ability to realize different classes
of artifacts and the associated computational costs.
An organization enters a competition if the expected
reward, estimated by considering its probability of
success and the number of potential competitors,
exceeds the estimated realization cost and the
necessary computational resources are available.
Organizations may join ongoing competitions as
their resources become available.

\subsection{SDR Artifact Realization and Verification}
\label{subsec:sdr-realization}

Initially, the laboratory publishes four task artifacts
concerning channel characterization, radio I/O,
packet modulation, and packet decoding, whose
realization can be pursued concurrently.

Depending on the nature of the artifact, verification
involves numerical tests or experiments on the physical
testbed. For example, candidate decoding modules are
evaluated using synthetic signals and IQ samples
captured on the radios.

The signal transmitted by one of the radios is
artificially attenuated by 28~dB, without the provider
organizations being aware of the impairment.
Once the channel characterization artifact becomes
available, a diagnosis task artifact is published,
whose realization can exploit the measurements
previously obtained.

Finally, organizations compete to establish the
communication link by composing the accepted
software artifacts and exploiting the diagnostic
result.
The laboratory verifies that the accepted software
artifacts are actually used and that the link
satisfies the PDR requirements of the target artifact.

{}

\begin{table}[t]
    \centering
    \caption{Median communication latency of IoA
    operations (ms).}
    \label{tab:communication-latency}
    \footnotesize
    \setlength{\tabcolsep}{3pt}
    \begin{tabular}{lrrrr}
        \hline
        \textbf{Operation} &
        \textbf{HTTP Poll} &
        \textbf{HTTP LP} &
        \textbf{MQTT} &
        \textbf{NATS} \\
        \hline
        Task discovery        & 119.93 & 7.83 & \textbf{1.74} & 2.30 \\
        Artifact retrieval    & \textbf{1.46} & 4.03 & 3.69 & 3.10 \\
        Artifact submission   & \textbf{3.77} & 4.31 & 5.67 & 6.30 \\
        Verdict dissemination & 156.44 & 6.92 & \textbf{1.50} & 1.88 \\
        Competition closure   & 140.24 & 4.57 & \textbf{1.60} & 2.16 \\
        \hline
    \end{tabular}
\end{table}

\begin{table*}[t]
    \centering
    \caption{Organization AI models, computational costs,
    and participation in artifact realization.}
    \label{tab:ioa-providers}
    \footnotesize
    \setlength{\tabcolsep}{3pt}
    \renewcommand{\arraystretch}{1.1}
    \begin{tabular*}{\textwidth}
        {@{\extracolsep{\fill}}llllcccccccc@{}}
        \toprule
        \textbf{Model} &
        \textbf{Hosting} &
        \textbf{Backend} &
        \textbf{Effort} &
        \makecell[c]{\textbf{Cost}\\(USD/Mtoken)} &
        \makecell[c]{\textbf{Type}\\ Reward} &
        \makecell[c]{\textbf{T1}\\(0.95)} &
        \makecell[c]{\textbf{T2}\\(1.40)} &
        \makecell[c]{\textbf{T3}\\(0.30)} &
        \makecell[c]{\textbf{T4}\\(0.175)} &
        \makecell[c]{\textbf{T5}\\(6.40)} &
        \makecell[c]{\textbf{T6}\\(0.60)} \\
        \midrule

        GPT-OSS 20B & Local & Ollama & Low
        & 0.10 / 6.49$^{*}$ & SP
        & -- & $\checkmark$ & $\checkmark$
        & -- & $\times$ & $\times$ \\

        Qwen3-Coder-Next 80B & Local & Ollama & --
        & 0.28 / 11.24$^{*}$ & SP
        & $\times$ & -- & -- & --
        & $\times$ & $\times$ \\

        GPT-6 Luna & Remote & Codex CLI & Medium
        & 0.10 / 0.50 & GP
        & $\times$ & -- & $\times$
        & $\checkmark$ & $\times$ & $\checkmark$ \\

        GPT-6 Sol & Remote & Codex CLI & Medium
        & 2.00 / 10.00 & GP
        & $\checkmark$ & $\times$ & -- & -- & -- & -- \\

        Claude Opus 5.5 & Remote & Claude CLI & Medium
        & 4.00 / 20.00 & GP
        & -- & -- & -- & -- & $\checkmark$ & -- \\

        Claude Opus 5.5 & Remote & Claude CLI & Medium
        & 4.00 / 20.00 & SP
        & -- & -- & -- & -- & -- & -- \\

        \bottomrule
    \end{tabular*}
    \par\smallskip
    \raggedright\scriptsize
    GP: general-purpose; SP: specialized.
    $\checkmark$: winner;
    $\times$: attempted without winning;
    --: no attempt.
    Costs refer to input/output token prices;
$^{*}$equivalent prices assuming 1~USD per GPU-hour
and measured input/output throughputs of
2,783/42.8 tokens/s for GPT-OSS and
978/24.7 tokens/s for Qwen..
\end{table*}

\section{Experimental Evaluation}
\label{sec:experimental-evaluation}

{}

We investigate the performance of existing
communication protocols in supporting IoA operations
and, with reference to the SDR scenario, the implications
of allowing independent organizations to contribute
to the realization of a common objective.

\subsection{Communication Performance}
\label{subsec:communication-performance}

Different types of IoA messages give rise to different
communication patterns and may therefore benefit from
the adoption of different communication protocols.
We investigate this aspect by measuring the latency
of five operations involved in artifact realization:
task discovery, artifact retrieval, artifact submission,
verdict dissemination, and competition closure
notification.

The experiments involve 16 emulated organizations
distributed across two hosts. We consider HTTP
polling with a polling interval of 250~ms, HTTP
long-polling, MQTT~5.0, and NATS. To isolate
communication performance, we impose a fixed task
execution time of 1~s and negligible verification time.

Table~\ref{tab:communication-latency} reports the
median latency measured for each operation.
When HTTP polling is employed, organizations become
aware of newly published task artifacts and changes
in the state of ongoing competitions only upon
querying the marketplace. The resulting delays may
postpone participation in competitions or cause
organizations to continue consuming computational
resources after the corresponding artifact has
already been accepted.

Message-oriented communication protocols such as
MQTT and NATS allow such information to be
disseminated as soon as it becomes available.
MQTT achieves median latencies below 2~ms for
task discovery, verdict dissemination, and
competition closure notification.

Conversely, HTTP achieves the lowest latencies
for artifact retrieval and submission, which
involve direct request/response exchanges
initiated by the organizations.

None of the considered protocols
achieves the lowest latency for all operations.
The IoA protocol stack, however, allows different
communication protocols to coexist; 
therefore, we may employ HTTP for artifact retrieval and
submission and MQTT for the remaining operations.

\subsection{Competitive Artifact Realization}
\label{subsec:competitive-realization}

We compare the realization of the target artifact
by each of the six organizations reported in
Table~\ref{tab:ioa-providers} with its realization
through the IoA.
In the former case, each organization is given an
overall time budget of 120 minutes, whereas in the
latter case task deadlines range from 7 to 15 minutes.
In both scenarios, organizations have access to the
same physical testbed and artifact acceptance is
subject to the same verification criteria.
Computational costs are estimated using the token
prices reported in Table~\ref{tab:ioa-providers}.

\begin{figure}[t]
    \centering
    \includegraphics[width=\columnwidth]
        {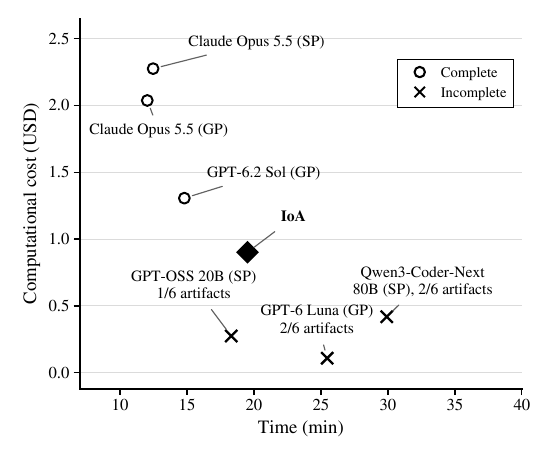}
    \caption{Time and computational cost of individual
    and competitive artifact realization.}
    \label{fig:realization-cost-time}
\end{figure}

As shown in Fig.~\ref{fig:realization-cost-time},
only three of the six organizations successfully
realize the target artifact individually.
Through the IoA, instead, the target artifact is
realized by combining contributions from four
organizations. Although its realization takes longer
than successful individual realizations, the
computational cost of the winning attempts is
31--60\% lower.

Interestingly, as can be observed from
Table~\ref{tab:ioa-providers}, four of the six
constituent artifacts are provided by organizations
that could not independently realize the target.
Furthermore, organizations relying on relatively
small, locally hosted AI models can successfully
compete with organizations having access to more
advanced commercial models and obtain positive
economic gains.

The decomposition of complex objectives into
independently verifiable artifacts thus allows
organizations with heterogeneous capabilities to
complement each other while competing for the
realization of individual artifacts.

The results also show that organizations relying
on the same AI model may make different decisions
regarding their participation in a competition
due to differences in their expected realization
costs and rewards.
By adjusting the offered rewards, the requester
can influence the set of organizations interested
in the realization of an artifact without requiring
any prior knowledge of their capabilities.
{}
\section{Conclusions}
\label{sec:08}

In this paper, we have proposed the Internet of
Artifacts (IoA), an architectural paradigm in which
artifacts, rather than AI agents, constitute the
fundamental abstraction. The IoA enables organizations
to pursue their objectives by exploiting artifacts and
capabilities available across independent administrative
domains. The experimental results obtained with our
prototype illustrate the potential benefits of such
an approach and the convenience of decoupling the
semantics of IoA messages from the communication
protocols employed for their exchange.

The architectural perspective introduced by the IoA
opens up new research directions in the design of
networking mechanisms and protocols.
In particular, in the IoA the destination of a message
might not be known at the time of its generation, as
the objective is to reach organizations that own
artifacts with given features or that have the
capabilities and interest in realizing them.
The design of scalable routing mechanisms based on
the semantics of artifact descriptions and requirements
is therefore of particular interest.

Furthermore, the realization of complex artifacts may
involve a large number of organizations and generate
a considerable amount of signaling traffic.
Mechanisms are needed to control the propagation of
requests, selectively disseminate information regarding
the evolution of artifacts, and maintain consistency
of the information available at different organizations.
Of particular importance is the timely dissemination
of competition outcomes, as delays may result in
unnecessary consumption of computational resources.

Our experimental investigation has been carried out
in a controlled networking environment involving a
limited number of organizations. Future research will
investigate the performance of the IoA in large-scale
deployments, in the presence of heterogeneous network
conditions, intermittent connectivity, and
administratively independent networking domains.
{}


\end{document}